\documentclass[twocolumn,prd,superscriptaddress,preprintnumbers,nofootinbib]{revtex4-1}[11pt]
\usepackage{amsmath,amssymb,graphicx}
\graphicspath{{figs/}}
\usepackage{epsf,verbatim}
\usepackage{hyperref}
\usepackage{comment}
\usepackage{color}
\usepackage{slashed}
\usepackage{subfigure}
\usepackage{comment}
\usepackage{mdwlist, paralist}
\usepackage{rotating}
\usepackage{bm}
\usepackage{multirow}
\usepackage{lipsum}
\usepackage{fontawesome5}
\usepackage{orcidlink}

\newcommand{\beq}{\begin{equation}}
\newcommand{\eeq}{\end{equation}}
\newcommand{\bal}{\begin{align}}
\newcommand{\eal}{\end{align}}
\newcommand{\bit}{\begin{itemize}}
\newcommand{\eit}{\end{itemize}}
\newcommand{\ben}{\begin{enumerate}}
\newcommand{\een}{\end{enumerate}}

\renewcommand{\eqref}[1]{Eq.~(\ref{#1})}

\newcommand{\f}{\frac}
\newcommand{\abs}[1]{\left| #1 \right|}

\begin{document}     

\title{Black Hole Cold Brew: Bose--Einstein Condensate}

\author{Wei-Xiang Feng\,\orcidlink{0000-0002-9048-2992}}
\email{wxfeng@mail.tsinghua.edu.cn}
\affiliation{Department of Physics, Tsinghua University, Beijing 100084, China}

\author{Hai-Bo Yu\,\orcidlink{0000-0002-8421-8597}}
\email{haiboyu@ucr.edu}
\affiliation{Department of Physics and Astronomy, University of California, Riverside, CA 92521, USA}

\author{Yi-Ming Zhong\,\orcidlink{0000-0001-9922-6162}}
\email{yiming.zhong@cityu.edu.hk}
\affiliation{Department of Physics, City University of Hong Kong, Kowloon, Hong Kong SAR, China}


\begin{abstract}
We investigate the dynamical instability of a self-gravitating thermal system consisting of bosonic particles. Using a truncated Bose--Einstein distribution and solving the Tolman--Oppenheimer--Volkoff equation, we determine marginally stable configurations following Chandrasekhar's criterion. In particular, we identify the critical number density above which the Bose--Einstein condensation (BEC) is inevitable. Although the condensate pressure from the repulsive self-interaction in BEC is supporting the mass in Newtonian gravity, it drives the instability in general relativity. We discuss implications for the formation of high-redshift black holes from bosonic or ultralight dark matter.
\end{abstract}

\pacs{Valid PACS appear here}
                                               
\maketitle

\section{Introduction}
Black holes are an inevitable consequence of gravitational collapse in Einstein’s general relativity, and their existence is established by a wide array of observations — from high-redshift quasars~\cite{Mortlock:2011wz,Wu:2015vd,Banados:2017unc,Wang:2018tr,Onoue:2019ty,Matsuoka:2019vy,Yang:2020ut,Wang:2021ve,Larson:2023aa} and stellar-dynamical measurements~\cite{Schodel:2002py,Ghez:2008ms,GRAVITY:2018ofz} to gravitational-wave detections ~\cite{LIGOScientific:2016aoc,Olsen:2022pin,KAGRA:2021duu,LIGOScientific:2025rid} and recent JWST results~\cite{Matthee:2023utn,Harikane:2023aa,Kocevski:2023aa,Pacucci:2023oci,Maiolino:2023bpi}. Stellar-mass black holes typically arise from the collapse of massive stars. The formation of supermassive black holes ranging from $\sim10^6{\rm\,M}_\odot$ to $10^9{\rm\,M}_\odot$, especially those already present at very high redshift, remains challenging to explain~\cite{Inayoshi:2019fun,Woods:2018lty,Haemmerle:2020iqg,Volonteri:2021sfo}. Proposed formation pathways include direct collapse of pristine gas in proto-galaxies~\cite{Rees:1984si,Bromm:2002hb,Begelman:2006db}, primordial black holes formed in the early Universe~\cite{Carr:2025kdk,Bird:2016dcv,Sasaki:2016jop,Jedamzik:2020omx,Carr:2020gox,Musco:2023dak,Andres-Carcasona:2024wqk,Feng:2024obn,Zhang:2025tgm}, and gravothermal collapse of self-interacting dark matter halos~\cite{Balberg:2001qg,Pollack:2014rja,Feng:2020kxv,Meshveliani:2022rih,Jiang:2025jtr,Roberts:2025poo,Feng:2025rzf,Choquette:2018lvq,Xiao:2021ftk,Fernandez:2022zmc,Shen:2025evo}.

When investigating scenarios for black hole formation, we need to examine the conditions under which a system can trigger dynamical instability in general relativity~\cite{Feng:2021rst,Feng:2022fuk,Kehrer:2024dga,Haemmerle:2024szf,Feng:2025ybf,Freese:2025dmo}. In recent studies, we have analyzed the dynamical instability of gravothermal spheres in which the particles follow truncated Maxwell--Boltzmann~\cite{Feng:2021rst} and Fermi--Dirac distributions~\cite{Feng:2025ybf}. Rather than stabilizing these configurations, pressure, whether arising from thermal motion or from Pauli blocking, can in fact promote the onset of instability. For the Maxwell--Boltzmann distribution, a boundary temperature exceeding $10\%$ of the particle mass is required for thermal pressure to drive the collapse. By contrast, in the Fermi--Dirac case, the instability can be triggered even at low temperatures due to the additional contribution of Fermi degeneracy pressure.

In this work, we investigate the instability conditions by assuming that the particles in the collapsing sphere follow a Bose--Einstein distribution, under which a Bose--Einstein condensate (BEC) may form. In contrast to the Fermi--Dirac case, a gravothermal sphere obeying Bose--Einstein statistics can barely induce the instability of collapse into a Chandrasekhar-mass-scale black hole at low temperatures~\cite{Kaup:1968zz,Ruffini:1969qy,Colpi:1986ye}. As in the classical Maxwell--Boltzmann case, a high boundary temperature is typically required, indicating that the instability is sourced by thermal pressure. However, if the bosons carry repulsive self-interactions~\cite{Colpi:1986ye}, the formation of a BEC at low temperatures can instead induce the instability, providing an alternative pathway to collapse in the cold regime.  

We use a truncated Bose--Einstein distribution function and solve the Tolman–Oppenheimer–Volkoff (TOV) equation~\cite{Tolman:1939jz,Oppenheimer:1939ne} to map out the parameter region in which thermal pressure can trigger the instability, based on Chandrasekhar’s criterion~\cite{Chandrasekhar:1964zza,Chandrasekhar:1964zzb}. In this case, we show that the instability region is similar to that obtained using a Maxwell--Boltzmann distribution: a high boundary temperature, on the order of $10\%$ of the particle mass, is required to trigger instability. Furthermore, we employ a relativistic extension of the Gross–Pitaevskii equation~\cite{Dalfovo:1999bec} to model the BEC phase by treating it as a coherent complex scalar field obeying the Klein–Gordon equation with a quartic, repulsive self-interaction~\cite{Colpi:1986ye}. We obtain marginally stable configurations by solving the TOV equation for the BEC and determine their critical masses for black hole formation. We also discuss the implications of these results for estimating the black hole masses predicted in this scenario. In addition, we explore cases in which thermal and condensed bosons coexist and form a mixed configuration.

The rest of the paper is organized as follows. In Sec.~\ref{sec:method}, we present our model and discuss the critical number density for BEC formation at a given temperature. In Sec.~\ref{sec:thermal}, we map out the parameter space in which the instability is sourced by thermal pressure. In Sec.~\ref{sec:bec}, we analyze the instability conditions for purely condensed bosons. In Sec.~\ref{sec:mass}, we determine the critical masses and discuss their implications for the formation of massive black holes in the early Universe. In Sec.~\ref{sec:mix}, we discuss cases in which thermal and condensed bosons coexist and form a mixed configuration. We conclude in Sec.~\ref{sec:con}. Appendix~\ref{sec:eos_tov} presents detailed expressions for thermodynamic quantities in the model. Appendix~\ref{sec:index} provides expressions for the averaged adiabatic index and the critical index. Appendix~\ref{sec:solution} lists the numerical results in tabulated form.

\section{The Bose--Einstein model} 
\label{sec:method}
We introduce a truncated Bose--Einstein distribution function for modeling the ideal-gas sphere with a boundary radius of $R$~\cite{Feng:2021rst,Feng:2025ybf},
\begin{equation}
\label{eq:distribution}
f(\epsilon)=
\begin{cases}
\displaystyle \frac{1-e^{(\epsilon-\epsilon_c)/k_B T}}{e^{(\epsilon-\mu)/k_B T}-1}, & \epsilon \le \epsilon_c,\\[4pt]
0, & \text{otherwise.}
\end{cases}
\end{equation}
where $\epsilon$ is the kinetic energy, $\epsilon_c$ the cutoff energy, $T$ the temperature, and $\mu$ the chemical potential with the rest energy $mc^2$ being subtracted. These physical quantities depend on the radius $r$ of the sphere with $r\leq R$. $k_B$ is the Boltzmann constant. From Bose--Einstein statistics, we require $\mu\leq0$. Thus, the quantum effect becomes important and BEC can occur when $e^{(\epsilon-\mu)/k_BT}\simeq1$, i.e., $\mu\approx0$ for bosons at the lowest energy state $\epsilon\approx0$.

For convenience, we introduce the dimensionless variables, cutoff function $w(r)\equiv\epsilon_c(r)/k_B T(r)$, degeneracy $\alpha(r)\equiv\mu(r)/k_BT(r)$, and boundary temperature $b\equiv k_B T(R)/mc^2$ as in Refs.~\cite{Feng:2021rst,Feng:2025ybf}. In Appendix~\ref{sec:eos_tov}, we provide detailed expressions for thermodynamics quantities using these variables. Here, we briefly summarize the relevant parameters used to characterize the quantum and relativistic regimes. From the Tolman–Klein law~\cite{Tolman:1930ona,Klein:1949}, we have the following relation, 
\begin{equation}
\label{eq:cutoff}
w(r)=\alpha(r)-\alpha (R).
\end{equation}
In the limit $r=R$, Eq.~\ref{eq:cutoff} yields $w(R)=0$, i.e., the cutoff energy vanishes at the outer boundary, as expected for a self-gravitating system. Note $\alpha(R)=0$ corresponds to the maximal allowed value of the degeneracy parameter at the boundary, at which point no bosons occupy the thermal states.

The normalized cutoff energy~\cite{Feng:2021rst}
\begin{equation}
\label{eq:Norm_cutoff}
bw(r)=\frac{\epsilon_c(r)/mc^2}{1+\epsilon_c(r)/mc^2}
\end{equation}
is useful for assessing whether the system is close to the onset of dynamical instability, which in turn imposes constraints on $b$ and $w(0)$. Our previous studies showed that $bw(0)\gtrsim0.3$ is required for the instability to occur according to the Chandrasekhar's criterion $\langle\gamma\rangle<\gamma_{\rm cr}$~\cite{Feng:2021rst,Feng:2025ybf}. Equivalently, the 3D central velocity dispersion of particles in the sphere must be $v/c \gtrsim 0.57$.  

\begin{figure}[t]
\centering
   \includegraphics[width=0.46\textwidth]{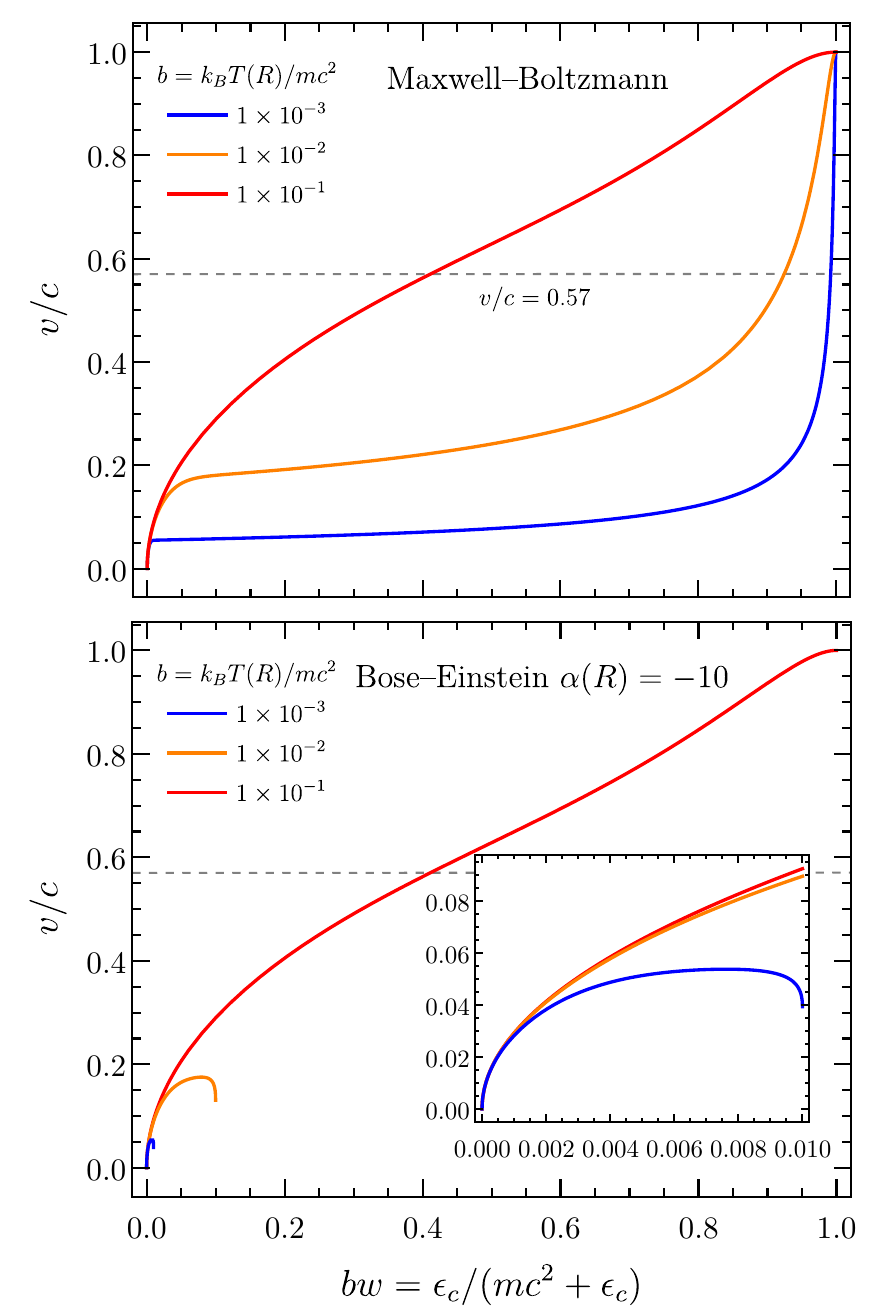}
   \caption{Three-dimensional velocity dispersion $v/c$ as functions of the cutoff energy $bw$ for the Maxwell–Boltzmann distribution (top) and Bose--Einstein distribution (bottom) with $\alpha(R)=-10$. Results are shown for boundary temperatures $b = k_B T(R)/mc^2 = 10^{-3}$ (blue), $10^{-2}$ (orange), and $10^{-1}$ (red). The horizontal dashed lines in the top and bottom panels indicate $v/c = 0.57$. Dynamical instability could happen when $v/c \gtrsim 0.57$ in the classical regime~\cite{Feng:2021rst}. The inset in the bottom panel zooms in on the low-temperature regime ($b=10^{-3}$ and $10^{-2}$), illustrating that the velocity dispersion remains well below the relativistic instability threshold as the available phase space for thermal bosons becomes saturated.}
   \label{fig:eosBE_vdis}
\end{figure}

In Fig.~\ref{fig:eosBE_vdis}, we show the velocity dispersion $v/c=\sqrt{3p/\rho c^2}$ as a function of the cutoff energy. In the classical Maxwell–Boltzmann limit (top panel), reaching the instability threshold ($v/c \gtrsim 0.57$) requires substantially increasing either the boundary temperature or the cutoff energy, or both. For a given cutoff energy $bw$, the equation of state is primarily governed by the boundary temperature $b$: higher temperatures lead to a softer state, characterized by larger $v/c$. Since the Maxwell--Boltzmann limit corresponds to $\alpha(R)\rightarrow-\infty$, there is essentially no limit on $w(r)$ from Eq.~\ref{eq:cutoff}. Therefore, even for the low temperature $b=10^{-3}$, the instability condition can be achieved by increasing $w$ such that $bw\approx1$. Note we have omitted the explicit ``$r$'' dependence, as 
the condition in Eq.~\ref{eq:Norm_cutoff} holds for any radius as long as $r<R$. 

However, this is not the case for the Bose--Einstein distribution as shown in Fig.~\ref{fig:eosBE_vdis} (bottom panel). For the low boundary temperatures $b=10^{-2}$ and $10^{-3}$, the instability condition cannot be achieved, assuming $\alpha(R)=-10$, which can be understood as follows. Since $\alpha(r)\leq0$ as the chemical potential must not be positive in Bose--Einstein statistics, we have $w(r)\leq-\alpha(R)$ from Eq.~\ref{eq:cutoff}. At a low temperature, say $b=10^{-3}$, the state can never be softened, as the cutoff energy $bw$ could at most approach $bw=-b\alpha(R)=10^{-2}$ for $\alpha(R)=-10$. In fact, this determines the critical number density that the bosons will condense into a BEC at a given temperature, as we discuss below. 

\begin{figure}[t]
\centering
   \includegraphics[width=0.48\textwidth]{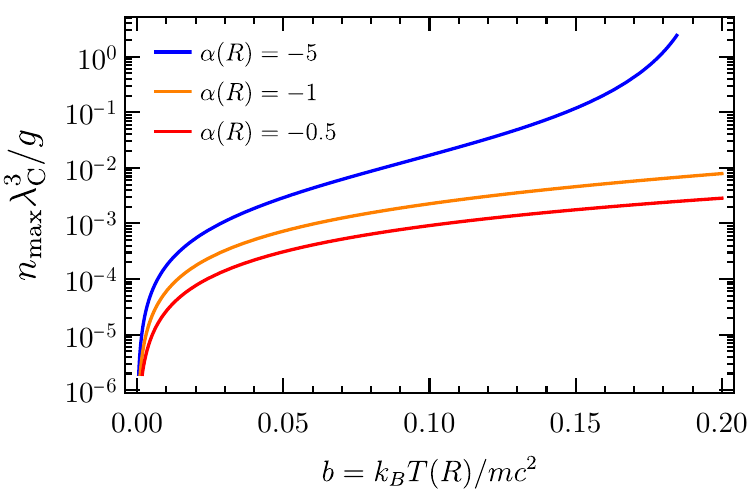}
   \caption{Critical number density $n_{\rm max}\lambda_{\rm C}^3/g$ as functions of temperature $b=k_BT(R)/mc^2$ given the phase space in Eq.~\ref{eq:distribution} saturated at $w_{\rm max}=-\alpha(R)$, where $\lambda_{\rm C}=\hbar/mc$ is the reduced Compton wavelength.}
   \label{fig:critical_num}
\end{figure}

From the distribution function Eq.~\ref{eq:distribution}, we can determine the critical number density 
\begin{equation}
\label{eq:critical_num}
n_{\rm max}\equiv n(b,w=w_{\rm max}, \alpha(R))
\end{equation}
for the BEC formation when the particle occupation number saturates the phase space at $w=w_{\rm max}=-\alpha(R)$; see Eq.~\ref{eq:eos} for a detailed expression of number density $n$. Fig.~\ref{fig:critical_num} shows $n_{\rm max}\lambda^3_{\rm C}/g$ of thermal bosons as functions of temperature $b=k_BT(R)/mc^2$ for $\alpha(R)=-5, -1$ and $-0.5$. Note that $\lambda_C=\hbar/mc$ is the reduced Compton wavelength and $g=1$ is the degree of freedom. For a given temperature, the BEC formation threshold is lower as $\alpha(R)$ increases because the available number density for thermal bosons decreases. Therefore if the total number of bosons is conserved, the excess must condense into a BEC.

\section{Thermal bosons}
\label{sec:thermal}
We first consider a sphere composed of purely thermal bosons. For a given set of parameters $\{b,w(0),\alpha(R)\}$ and if there is no BEC in the sphere, we follow the same procedure as in Refs.~\cite{Feng:2021rst,Feng:2025ybf} and obtain the profile of $w(r)$ by solving the TOV equation
\begin{equation}
\label{eq:tov}
\frac{{\rm d} w(r)}{{\rm d} r}=-\f{G}{r c^2}\left[\frac{1-bw(r)}{b}\right]\frac{4\pi p(r)r^3+{M(r)c^2}}{rc^2-2 GM(r)},
\end{equation}
where the enclosed mass is $M(r)=4\pi\int_0^r r'^2\rho{\rm~d}r'$ and $p(r)$ is the pressure profile. The associated boundary conditions are: $M(0)=0$ and $w(0)=\epsilon_c(0)/k_B T(0)$ at $r=0$; $M(R)=M$ and $w(R)=0$ at $r=R$. 
We then find the marginally stable configuration satisfying $\langle\gamma\rangle=\gamma_{\rm cr}$; see also Appendices~\ref{sec:eos_tov}, \ref{sec:index} and \ref{sec:solution} for details and numerical results. 

\begin{figure*}[t]
\centering
   \includegraphics[width=1.0\textwidth]{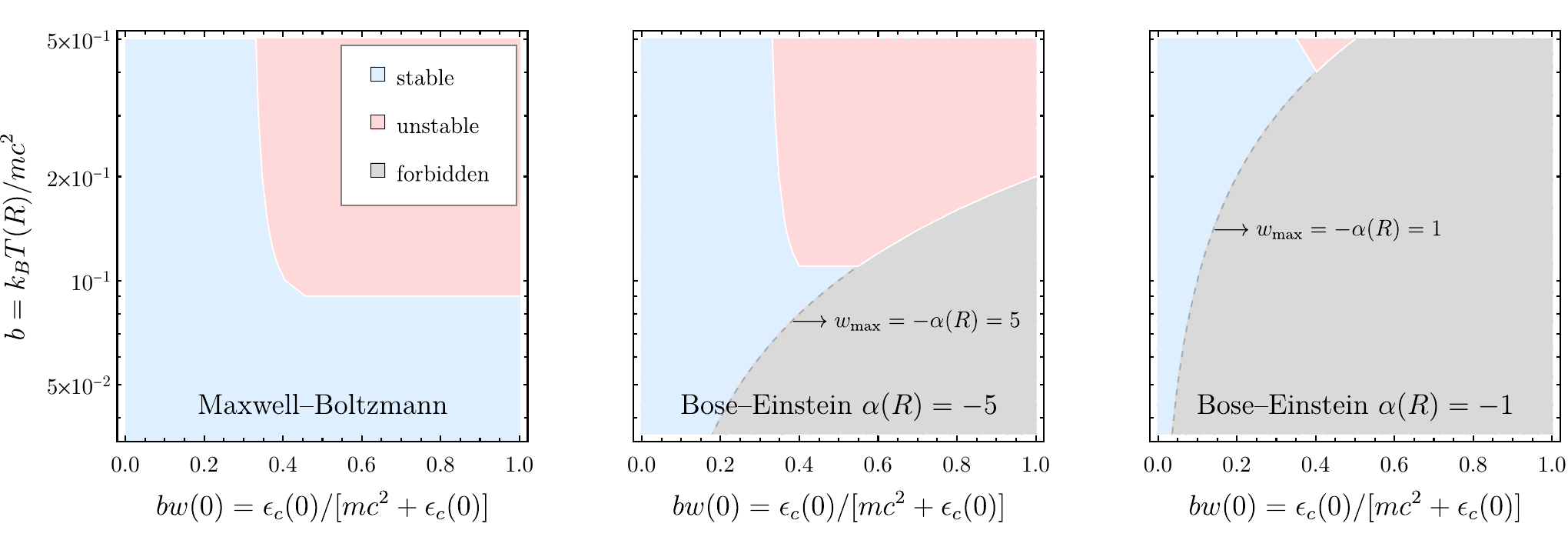}
   \caption{Parameter space for stable ($\langle \gamma \rangle > \gamma_{\rm cr}$, blue shaded) and unstable ($\langle \gamma \rangle < \gamma_{\rm cr}$, red shaded) configurations in the plane of central cutoff energy $bw(0)$ versus boundary temperature $b$ for the Maxwell–Boltzmann distribution (left) and the Bose--Einstein distribution with $\alpha(R)=-5$ (middle) and $-1$ (right). The forbidden region (gray shaded) means there is no phase space for thermal bosons to populate. In the classical regime, instability occurs only when $b \gtrsim 0.1$.  The gray dashed line delineates the available ($w<w_{\rm max}$) and the forbidden ($w>w_{\rm max}$, gray shaded) regions for thermal bosons. The available region shrinks as $\alpha(R)$ increases, and the threshold of temperature on the instability $b\gtrsim0.1$ for $\alpha(R)=-5$ increases up to $b\gtrsim0.4$ for $\alpha(R)=-1$ as the available unstable region diminishes.}
   \label{fig:regionsBE}
\end{figure*}

In Fig.~\ref{fig:regionsBE}, we show the stable (blue shaded) and unstable (pink shaded) regions in the plane of the boundary temperature $b$ and the central cutoff $bw(0)$ for the degeneracy $\alpha(R)=-50$, $-5$, and $-1$, covering the classical toward near-quantum regime. In the classical limit where we set $\alpha(R)=-50$, the instability can occur when the boundary temperature $b>0.09$ and the central cutoff is $bw(0)\gtrsim0.35$, corresponding to the relativistic regime; see Eq.~\ref{eq:Norm_cutoff}. When $\alpha(R)$ increases to $-5$ and $-1$, the available phase space for thermal bosons shrinks significantly, resulting in the ``forbidden'' region (gray shaded), where no phase space is available to populate thermal bosons. The boundary is set by the condition $w(0)=w_{\rm max}=-\alpha(R)$. 
Accordingly, the $b$ value for triggering instability increases as well: $b>0.11$ for $\alpha(R)=-5$, whereas $b>0.4$ for $\alpha(R)=-1$.  

Overall, for the case of pure thermal bosons, the parameter space for the unstable region derived from the Bose--Einstein distribution is similar to that from the truncated Maxwell--Boltzmann distribution, as the instability is driven by thermal pressure. The only difference is that in the former the boundary temperature needs to further increase with degeneracy $\alpha(R)$, because the phase space for thermal bosons is reduced and a higher boundary temperature is needed to destabilize the sphere. For instance, for $\alpha(R)=-1$, $w(r)\leq w_{\rm max}=-\alpha(R)=1$, indicating that $\epsilon_c(r)\leq k_B T(r)$, i.e., the cutoff energy is less than the temperature. Therefore the system is in the evaporation regime, where it can only be destabilized in the high-temperature thermal bath such that $bw(r)\sim\mathcal{O}(0.1)$ in Eq.~\ref{eq:Norm_cutoff}. 
In contrast to the truncated Fermi--Dirac distribution, there is no Fermi degeneracy pressure for thermal bosons, so no relativistic instability will occur at low temperatures without BEC.

\section{Bose--Einstein condensation}
\label{sec:bec}
As the degeneracy parameter $\alpha(R)$ increases toward $0$, corresponding to a fully degenerate configuration, no available thermal bosons remain to drive the instability. In this limit, all bosons must reside in the ground state, forming a BEC. The equation of state of the BEC then becomes crucial for triggering the instability and initiating collapse. Note that Eq.~\ref{eq:distribution} does not apply to a BEC.

The simplest scenario of a self-gravitating BEC is when the ground-state bosons are non-interacting and supported solely by the Heisenberg uncertainty principle. In this case, the typical momentum of a boson confined within a characteristic size $R$ is $\sim \hbar/R$, which approaches $\sim mc$ as the configuration becomes relativistic. This implies a characteristic radius $R\sim \lambda_{\rm C}\equiv \hbar/(mc)$, the reduced Compton wavelength. Hydrostatic equilibrium for a relativistic bound state then requires a total mass $M\sim Rc^2/G$, yielding $M\sim \hbar c/(mG)=m_{\rm Pl}^2/m$, which is much smaller than the Chandrasekhar mass scale $\sim m_{\rm Pl}^3/m^2$ for fermions~\cite{McDermott:2011jp}. Consequently, the resulting black holes are far less massive than in the fermionic case for the same particle mass. However, this picture changes when a repulsive self-interaction is included: such an interaction allows the macroscopic BEC to reach masses scaling as $\sim m_{\rm Pl}^3/m^2$~\cite{Colpi:1986ye}, enabling the configuration to source the relativistic instability.

We consider a relativistic extension of the Gross--Pitaevskii equation governing a nonrelativistic BEC~\cite{Dalfovo:1999bec,Boehmer:2007um}, and model the condensate of non-thermal bosons by introducing a coherent complex scalar field $\varphi$, which obeys Klein--Gordon equation, with a quartic and repulsive self-interaction term,
\begin{equation}
V_{\rm int}(\varphi)=\frac{\lambda}{4}\abs{\varphi}^4~(\lambda>0),
\end{equation}
where $\lambda$ is a dimensionless self-interaction constant. In the Thomas--Fermi limit $\lambda m_{\rm Pl}^2/m^2\gg1$, the effective equation of state reads~\cite{Colpi:1986ye,Li:2013nal,Suarez:2015fga},
\begin{equation}
p=\frac{1}{3}\rho_\lambda c^2\left[\sqrt{1+\rho/\rho_\lambda}-1\right]^2,
\label{eq:bec_eos}
\end{equation}
with the fiducial density
\begin{equation}
\label{eq:bec_density}
\rho_\lambda=\frac{m}{3\lambda\lambda_{\rm C}^3}.
\end{equation}
The corresponding adiabatic index
\begin{equation}
\label{eq:index_bec}
\gamma=\frac{4}{3}\left[1+\frac{1}{2\sqrt{1+\rho/\rho_\lambda}}\right]
\end{equation}
and number density 
\begin{equation}
n=\frac{2}{3}\frac{\rho_\lambda}{m}\left(\sqrt{1+\rho/\rho_\lambda}-1\right)\sqrt{3\left(1+2\sqrt{1+\rho/\rho_\lambda}\right)}
\end{equation}
can be obtained with the aid of mass-energy conservation $\left(\partial\rho/\partial n\right)_s=\left(\rho+p/c^2\right)/n$~\cite{Feng:2021qkj}. The equation of state reduces to a nonrelativistic condensate as $\rho\ll\rho_\lambda$, i.e., $p\propto n^2\propto\rho^2/\rho_\lambda\ll\rho$ and $\gamma\rightarrow2$ ~\cite{Dalfovo:1999bec,Peebles:2000yy,Feng:2021qkj}. On the other hand, when $\rho\gg\rho_\lambda$, it becomes radiationlike $p\rightarrow\rho c^2/3$ and $\gamma\rightarrow4/3$. It is in this high-density regime that the relativistic instability can occur, as the equation of state becomes sufficiently softened.

For the sphere with a pure BEC, the TOV equation is given by
\begin{equation}
\label{eq:tov_bec}
\frac{{\rm d}p}{{\rm d}r}
=-\left(\rho c^2+p\right)\frac{G\left(4\pi p r^3+M(r)c^2\right)}{rc^2\left(rc^2-2GM(r)\right)}
\end{equation}
where $M(r)=4\pi\int_0^r r'^2\rho{\rm~d}r'$ is the enclosed gravitational mass. For a given value of $\rho(0)$ in Eq.~\ref{eq:bec_eos}, we solve Eq.~\ref{eq:tov_bec} with the boundary condition $p(R)=0$ and obtain a sequence of configurations that can be characterized by $\{M(R)=M, R, \langle\gamma\rangle, \gamma_{\rm cr}\}$, where $ \langle\gamma\rangle$ is the pressure-averaged adiabatic index according to Eq.~\ref{eq:index_bec} and $\gamma_{\rm cr}$ the corresponding critical value; see Appendix~\ref{sec:index}.  

We use Chandrasekhar's criterion $\langle\gamma\rangle=\gamma_{\rm cr}$ to find the marginally  stable configuration. We further calculate the fraction binding energy $\varepsilon\equiv\left(M_{\rm rest}-M\right)/M_{\rm rest}$ along the sequence, where $M_{\rm rest}=4\pi\int_0^R r^2mn(r)\left(1-2GM(r)/rc^2\right)^{-1/2}\!\!{\rm\,d}r$~\cite{Feng:2021rst}, and obtain the marginally stable configuration based on the turning-point method~\cite{Feng:2021rst}. 

\begin{figure}[t]
\centering
   \includegraphics[width=0.48\textwidth]{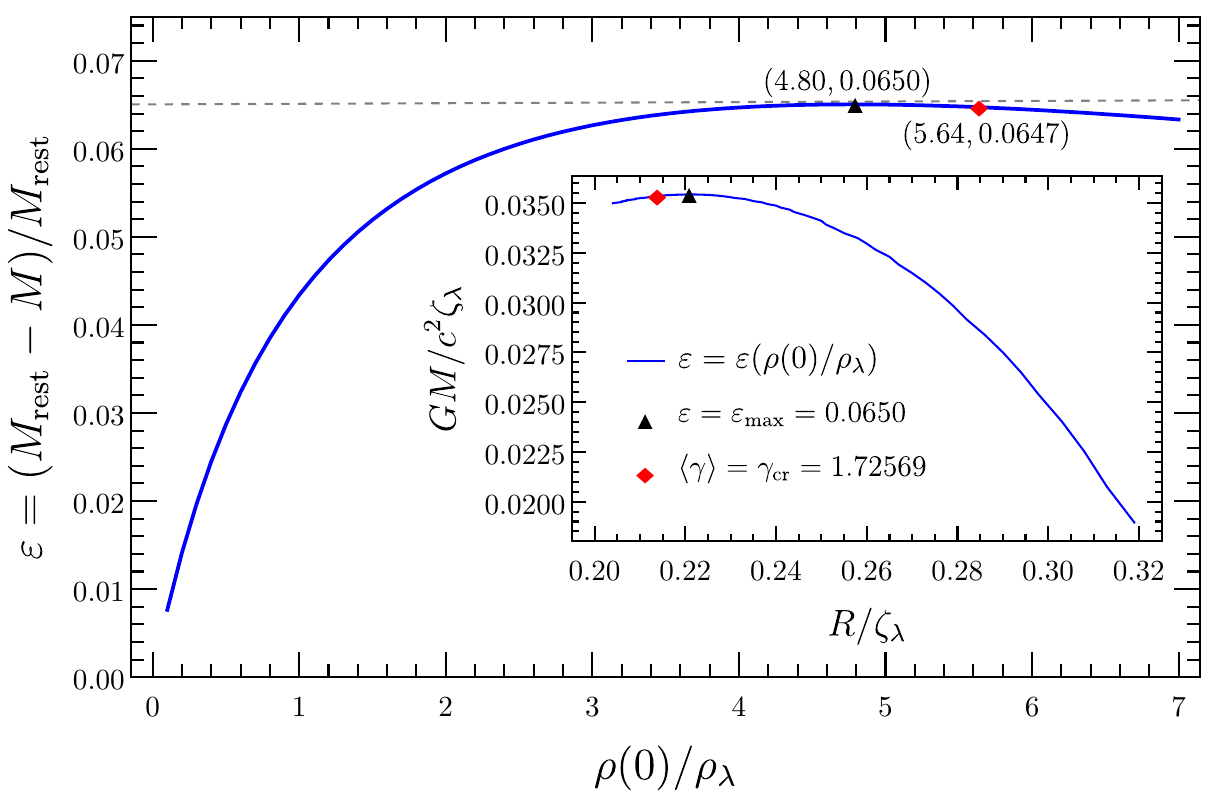}
   \caption{Fractional binding energy $\varepsilon$ vs. central density $\rho(0)$ along a sequence of equilibrium configurations of fully condensed spheres. The inset shows the corresponding mass--radius relation. The black triangle denotes the marginally stable configuration identified using the turning-point method, where the fractional binding energy reaches its maximum $\varepsilon_{\rm max}=0.0650$, whereas the red diamond denotes that identified using Chandrasekhar's criterion, $\langle\gamma\rangle=\gamma_{\rm cr}=1.72569$.}
   \label{fig:bec_seq}
\end{figure}

Fig.~\ref{fig:bec_seq} (main panel) shows the fractional binding energy $\varepsilon$ vs. the central density $\rho(0)/\rho_\lambda$ for the sequence of configurations satisfying the TOV equation Eq.~\ref{eq:tov_bec} (solid blue). We find that $\varepsilon$ increases with $\rho(0)/\rho_\lambda$, before reaching its maximum $\varepsilon_{\rm max}=0.065$ at $\rho(0)=4.80\rho_\lambda$ marked by a black triangle; afterward, $\varepsilon$ decreases mildly, denoting the unstable regime. For the marginally stable configuration identified using Chandrasekhar's criterion, we have $\varepsilon=0.0647$ and $\rho(0)=5.64\rho_\lambda$, where $\langle\gamma\rangle=\gamma_{\rm cr}=1.72569$; marked by a red diamond. The marginally stable configurations identified using both methods are well consistent. We also note that the instability condition based on Chandrasekhar's criterion is slightly more conservative. The trend is similar to the case with a classical Maxwell--Boltzmann distribution, as we showed previously~\cite{Feng:2021rst}.  

Fig.~\ref{fig:bec_seq} (inset panel) also shows the normalized mass vs. radius for the configurations following the trajectory denoted by the solid blue curve in the main panel. The normalization factor $\zeta_\lambda$ is set by Eq.~\ref{eq:bec_density}
\begin{equation}
\label{eq:bec_length}
\zeta_\lambda=\sqrt{\frac{c^2}{G\rho_\lambda}}=\sqrt{3\lambda}\,\lambda_{\rm C}\left(\frac{m_{\rm Pl}}{m}\right),
\end{equation}
For the marginally stable configurations, we have $\hat{M}=GM/c^2\zeta_\lambda\approx0.0353$ and $R/\zeta_\lambda\approx0.214$, with the one based on Chandrasekhar's criterion being slightly more compact. Thus, the compactness $C=GM/c^2R\approx0.165$, which is higher than $C\approx0.12$ of degenerate self-gravitating fermions~\cite{Feng:2025ybf}, due to the repulsive self-interaction in the BEC. In addition, the fractional binding energy of the marginally stable configuration for the BEC is about two times larger compared to the Maxwell-Boltzmann distribution ($\sim0.035$)~\cite{Feng:2021rst,Feng:2025ybf}. We have also checked that the BEC cannot form a gravitational bound state when $\rho(0)\gtrsim58.2\rho_\lambda$, where $M\gtrsim M_{\rm rest}$, as the equation of state becomes radiationlike ($p\simeq\rho c^2/3$); see Table~\ref{table:BEC} in Appendix~\ref{sec:solution}. 

\section{Black Hole Mass}
\label{sec:mass}
The critical mass for self-gravitating thermal bosons is essentially the same as the fermionic case~\cite{Feng:2025ybf}, while there is no available phase space for thermal bosons when $\alpha(R)$ approaches zero (Fig.~\ref{fig:regionsBE}), thus no mass to collapse.
 
In contrast, the critical mass becomes independent of temperature if all bosons form a condensate. 
For a pure BEC, as the fiducial length in this scenario depends on $\lambda$ given by Eq.~\ref{eq:bec_length}, the gravitational mass of the pure condensate
\begin{align}
M&=\frac{c^2\zeta_\lambda}{G}\hat{M}=\sqrt{3\lambda}~\frac{m_{\rm Pl}^3}{m^2}\hat{M} \nonumber\\
&=1.63\times10^{6}{\rm\,M}_\odot\left(\frac{\rm MeV}{mc^2}\right)^2\sqrt{3\lambda}\hat{M}
\end{align}
explicitly depends on $\lambda$.
Thus the critical mass according to $\left<\gamma\right>=\gamma_{\rm cr}$ in Fig.~\ref{fig:bec_seq} is
\begin{equation}
\label{eq:bec_critical_mass}
M\gtrsim0.061\,\lambda^{1/2}m^3_{\rm Pl}/m^2
\approx10^5{\rm\,M}_\odot\,\lambda^{1/2}\left(\frac{\rm MeV}{mc^2}\right)^2.
\end{equation}
In the Thomas--Fermi regime, $\lambda m_{\rm Pl}^2/m^2\gg1$, which implies the critical mass $10^5{\rm\,M}_\odot\,\lambda^{1/2}\left(mc^2/{\rm MeV}\right)^{-2}\gg\left(mc^2/{\rm eV}\right)^{-1}10^{-11}{\rm\,M}_\odot$.
For ultralight bosons as dark matter~\cite{Hui:2016ltb}, the boson mass ranges from $\gtrsim10^{-22}{\rm\,eV}/c^2$ to $\lesssim10{\rm\,eV}/c^2$, in order to describe dark halos from dwarf to galactic scales. Therefore, we have the critical mass $M\gg10^{11}{\rm\,M}_\odot$ for $m=10^{-22}{\rm\,eV}/c^2$ or $M\gg10^{-12}{\rm\,M}_\odot$ for $m=10{\rm\,eV}/c^2$ in the Thomas–Fermi regime.

However, the range of boson mass can be relaxed if we do not require the BEC to constitute all dark matter.
In particular, the boson mass could be even heavier if the condensate results from BCS--BEC crossover~\cite{Randeria:2013kda,Garani:2022quc}, in which the boson mass is not fundamental but determined by the fermion pairs. On the other hand, the constraint on the cross section, $\sigma=8\pi a_s^2$ with $a_s=\lambda\lambda_{\rm C}/8\pi$ the scattering length~\cite{Dalfovo:1999bec,Pethick:2001bec,Diehl:2007ri,Chavanis:2011cz,Ferreira:2020fam}\,\footnote{In our convention, the nonrelativistic limit
of Eq.~\ref{eq:bec_eos} yields
$p=\lambda\hbar^3\rho^2/(4m^4c)$.
Matching this expression to the Gross--Pitaevskii
equation of state,
$p=2\pi\hbar^2a_s\rho^2/m^3$,
gives the scattering length
$a_s=\lambda\lambda_{\rm C}/(8\pi)$.
The low-energy elastic scattering cross section
for identical bosons is then
$\sigma=8\pi a_s^2
=\lambda^2\hbar^2/(8\pi m^2c^2)$.
Note that the numerical prefactor depends on the
normalization of the scalar field and the quartic
self-interaction, as well as the convention adopted
for counting identical final states.}, favors
\begin{equation}
\label{eq:bec_sigma}
0.1{\rm\,cm^2/g}\lesssim\frac{\sigma}{m}=\frac{\lambda^2\hbar^2}{8\pi m^3c^2}\lesssim1.0{\rm\,cm^2/g}
\end{equation}
given the core structure in dwarf galaxies~\cite{Tulin:2017ara,Feng:2021qkj}.

\begin{figure}[t]
\centering
   \includegraphics[width=0.48\textwidth]{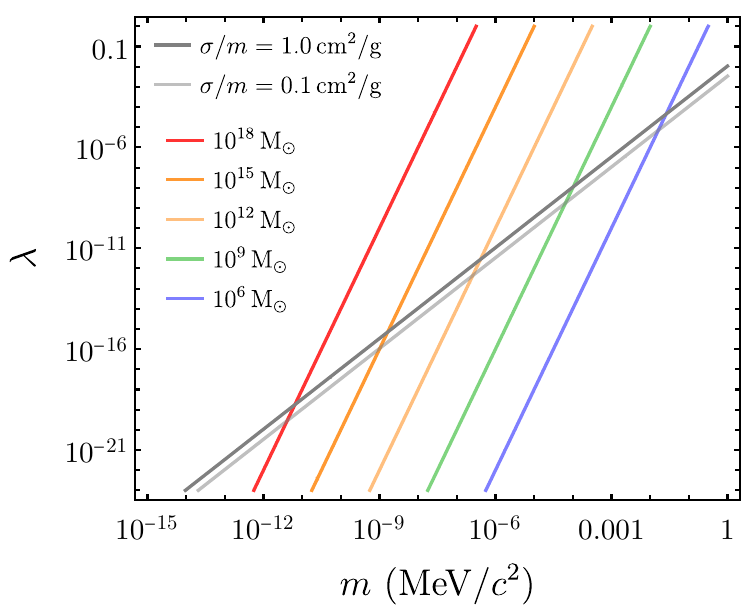}
   \caption{Contours of the BEC critical mass on the $m$--$\lambda$ plane. The colored lines represent critical masses ranging from $10^6{\rm\,M}_\odot$ to $10^{18}{\rm\,M}_\odot$, following Eq.~\ref{eq:bec_critical_mass}. The two gray lines correspond to the self-interaction cross sections per unit mass $\sigma/m=0.1$ and $1.0\,{\rm cm^2/g}$, according to Eq.~\ref{eq:bec_sigma}. Note that the contours of constant critical mass follow $\lambda\propto m^4$, whereas those of constant $\sigma/m$ follow $\lambda\propto m^{3/2}$. The intersections of the colored and gray lines indicate the boson masses and self-coupling strengths required for the formation of black holes of different mass scales through BEC collapse.}
   \label{fig:bec_mass}
\end{figure}

Fig.~\ref{fig:bec_mass} shows contours of the critical mass for a pure BEC in the $m$--$\lambda$ parameter space, ranging from $10^6{\rm\,M}_\odot$ to $10^{18}{\rm\,M}_\odot$. The critical mass depends on both the boson mass and the self-coupling strength. While Eq.~\ref{eq:bec_sigma} further fixes $\lambda$ such that the critical mass has a one-to-one correspondence of the boson mass. 
For example, a boson mass of $m=15{\rm\,keV}$ corresponds to a critical mass of $\sim10^6{\rm\,M}_\odot$, whereas $m=40{\rm\,eV}$ yields a critical mass of $\sim10^9{\rm\,M}_\odot$. This mass range is of particular observational interest if supermassive black holes originate from the direct collapse of BECs, as black holes more massive than $\sim10^{10}\textup{--}10^{11}{\rm\,M}_\odot$ may be difficult to observe through luminous disk accretion~\cite{King:2015aa,Inayoshi:2016aa,Yazdi:2016fyt}.

In the cosmological context, as shown in Ref.~\cite{Li:2013nal}, if the BEC accounts for all dark matter, cosmological constraints require $10^{15}{\rm\,eV/cm^3}\lesssim \rho_\lambda c^2\lesssim10^{17}{\rm\,eV/cm^3}$\,\footnote{In Ref.~\cite{Li:2013nal}, it is written as $1.9\times10^{-18}{\rm~eV}^{-1}{\rm cm^3}\leq\lambda\lambda_{\rm C}^3/mc^2\leq8\times10^{-17}{\rm~eV}^{-1}{\rm cm^3}$, or $4.17\times10^{15}{\rm\,eV/cm^3}\leq \rho_\lambda c^2\leq1.75\times10^{17}{\rm\,eV/cm^3}$ in our convention. The numerics here differ due to the coefficient of the self-interacting potential $\lambda\abs{\varphi}^4$.} and $m\geq2.4\times10^{-21}{\rm\,eV}/c^2$. As demonstrated in Sec.~\ref{sec:bec}, dynamically unstable yet gravitationally bound condensates can exist when $5\rho_\lambda\lesssim\rho(0)\lesssim60\rho_\lambda$ from overdense regions as the Universe expands. This suggests that they could generate black holes potentially before the matter--radiation equality era where the equation of state transitions from radiationlike to CDM-like phase~\cite{Li:2013nal}.

Given the constraints on $\rho_\lambda=m/3\lambda\lambda_{\rm C}^3$ and Eq.~\ref{eq:bec_sigma}, we obtain a critical mass of $M_{\rm crit}\approx0.0353\,(c^2/G)\zeta_\lambda\sim10^{15\textup{--}16}{\rm\,M}_\odot$ associated with the boson mass of $mc^2\sim10^{-3}\textup{--}10^{-4}{\rm\,eV}$; see Fig.~\ref{fig:bec_mass}. Interestingly, these masses fall within the regime of stupendously large black holes~\cite{Carr:2020erq}, for which primordial black holes could still contribute an appreciable cosmological abundance~\cite{Carr:2021bzv}. Such black holes are too massive to originate from conventional dark matter halo core collapse~\cite{Gerlach:2025vco,Lacki:2026wqq}. We also note that, although the cosmological constant~\cite{Boehmer:2005kk,Posada:2020svn,Feng:2021acd,Feng:2022fuk} can affect the dynamical instability, its effect is negligible for clump masses much smaller than $10^{21}{\rm\,M}_\odot$~\cite{Feng:2022fuk,Feng:2021acd}.

\section{Mixtures of condensed and thermal bosons}
\label{sec:mix}
\begin{figure}[t]
\centering
   \includegraphics[width=0.48\textwidth]{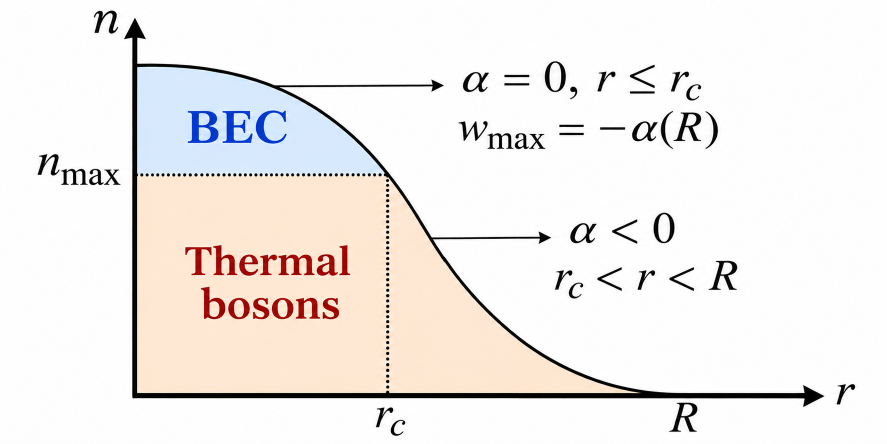}
   \caption{Schematic illustration of the number density profile of a self-gravitating sphere composed of condensed and thermal bosons, $n=n_{\rm bec}+n_{\rm thermal}$. Within the condensate core ($r\leq r_c$), the available phase space for thermal bosons is saturated at $w=w_{\max}=-\alpha(R)$, corresponding to $\alpha=0$. Bosons in excess of the critical number density $n_{\max}$ in Eq.~\ref{eq:critical_num} occupy the ground state, forming a BEC (blue shaded region). Outside the condensate core ($r_c<r<R$), only thermal bosons are present with $\alpha<0$. The orange shaded region represents the thermal component extending throughout the sphere.}
   \label{fig:bec_schematic}
\end{figure}

More generally, condensed and thermal bosons may coexist within a self-gravitating sphere. Here, we outline a possible two-fluid framework for modeling such mixed configurations. The truncated Bose–Einstein model requires $\alpha(r)\leq0$, thus by Eq.~\ref{eq:cutoff} we have $w(r)\leq-\alpha(R)$ and the cutoff function saturates at $r\leq r_c$, namely,
\begin{equation}
w(r\leq r_c)=w_{\rm max}=-\alpha(R)
\end{equation}
corresponding to $\alpha(r\leq r_c)=0$. 
Therefore, the limit $r_c=0$ corresponds to a purely thermal configuration, whereas $r_c=R$ in the absence of thermal bosons corresponds to a pure BEC; see also the schematic in Fig.~\ref{fig:bec_schematic}.

When a condensate forms, the system can be modeled as a mixture of two fluids with total number density $n=n_{\rm bec}+n_{\rm thermal}$. The \emph{thermal} component $n_{\rm thermal}$ is determined by $n_{\rm thermal}\leq n_{\rm max}$ in Eq.~\ref{eq:critical_num}, whereas the \emph{non-thermal} condensate $n_{\rm bec}$ resides in the ground state. In the two-fluid formalism, assuming no mutual interaction~\cite{Kodama:1972ky}, the total energy density $\rho=\rho_{\rm bec}+\rho_{\rm thermal}$, and the BEC happening at $r\leq r_c$ is governed by
\begin{equation}
\label{eq:tov_mix}
\frac{{\rm d}p_{\rm bec}}{{\rm d}r}
=-\left(\rho_{\rm bec}c^2+p_{\rm bec}\right)\frac{{\rm d}\Phi}{{\rm d}r}
\end{equation}
with the gravitational potential $\Phi(r)$ determined by
\begin{equation}
\label{eq:tov_phi}
\frac{{\rm d}\Phi}{{\rm d}r}
=\frac{G\left(4\pi p r^3+M(r)c^2\right)}{rc^2\left(rc^2-2GM(r)\right)},
\end{equation}
where $M(r)=4\pi\int_0^r r'^2\rho{\rm~d}r'$ and $p=p_{\rm bec}+p_{\rm thermal}$ are the enclosed gravitational mass and pressure, respectively. Within the condensate core, the thermal component saturates the available phase space given $\{b, w_{\rm max}\}$ for $r\leq r_c$. Outside the condensate core, where $n_{\rm bec}=0$, $w(r)$ for $r_c<r\leq R$ can be obtained by solving Eq.~\ref{eq:tov}.

As the condensate deepens the potential well and increases the cutoff energy for thermal bosons at $r\leq r_c$, Eq.~\ref{eq:Norm_cutoff} is applicable only for purely thermal component in $r> r_c$. Under the saturation prescription, however, the cutoff energy in the condensate core is determined using the Tolman relation $T(r)=T(R)e^{\Phi(R)-\Phi(r)}$~\cite{Tolman:1930ona}, together with $w_{\rm max}=\epsilon_c(r)/k_BT(r)$, yielding
\begin{equation}
\frac{\epsilon_c(r)}{mc^2}=bw_{\rm max}e^{\Phi(R)-\Phi(r)},\quad r<r_c
\end{equation}
with $\Phi(r)$ solved by Eq.~\ref{eq:tov_phi}. The thermodynamic quantities of the thermal component within the condensate core can then be evaluated using the local temperature and the saturated distribution function. A self-consistent treatment of the thermal and chemical equilibrium between the two components requires further investigation.

In addition, assuming that the two components undergo adiabatic perturbations with fixed local composition, the effective adiabatic index of the mixture given by
\begin{equation}
\gamma=\frac{\gamma_{\rm thermal}\,p_{\rm thermal}+\gamma_{\rm bec}\,p_{\rm bec}}{p_{\rm thermal}+p_{\rm bec}}
\end{equation}
is used to examine the stability of the mixture of self-gravitating bosons. The presence of a condensate core may significantly alter the instability conditions derived for purely thermal bosons, potentially allowing the instability to occur at lower temperatures. We leave the detailed analysis of the mixture case for future work. 

\section{Conclusions}
\label{sec:con}
In this work, we examined dynamical instability in the quantum regime, where a BEC core could dominate the system. We modeled the thermal bosons using a truncated Bose–Einstein distribution and the relativistic condensate using a complex scalar field with repulsive self-interactions. We investigated the instability conditions based on Chandrasekhar’s criterion. In the classical limit, the instability is driven by thermal pressure, requiring a high boundary temperature for the sphere to reach the instability threshold. In contrast, in the quantum regime, the condensate pressure can drive the onset of instability even at low temperatures. This opens up a new region of parameter space for exploring black hole formation. We numerically solved the TOV equation over a wide range of model parameters for the two extreme cases: thermal bosons and a pure condensate, and identified the critical configurations that are marginally stable. The numerical results are publicly available.

We also determined the critical mass associated with the onset of dynamical instability. In the classical regime, a high boundary temperature is favored for the onset of instability, and the critical mass increases with boundary temperature while being inversely proportional to the square of the particle mass. In contrast, in the pure BEC limit, where the instability is driven by the condensate pressure, the critical mass is independent of temperature and also depends on the self-coupling strength. We further discussed the implications of these results for black hole formation in scenarios where bosonic dark matter collapses into black holes. 

In future work, this study can be extended to mixed configurations of thermal and condensed bosons. As in the case of neutron stars, the presence of a BEC core could modify the equation of state and alter the instability conditions derived under the assumption of an ideal-gas model. In particular, it would be interesting to investigate condensates arising from the BCS–BEC crossover, in which the effective boson mass is determined by the properties of the constituent fermion pairs rather than by a fundamental scalar particle.

\section*{Acknowledgments}
WXF was supported by Tsinghua’s Shuimu Scholar Fellowship and the China Postdoctoral Science Foundation under Grant No.\,2024M761594. HBY was supported by the John Templeton Foundation under Grant No.\,63599. YZ was supported by the GRF Grants No.\,11302824 and No.\,11310925 from the Research Grants Council, University Grants Committee, and the Grants No.\,9610645 from the City University of Hong Kong. The opinions expressed in this publication are those of the authors and do not necessarily reflect the views of the funding agencies.

\bibliographystyle{JHEP} 
\bibliography{dibec}

\onecolumngrid
\appendix

\section{Equation of state of the truncated Bose--Einstein model}
\label{sec:eos_tov}
Following the same procedure as in Refs.~\cite{Feng:2021rst,Feng:2025ybf}, we introduce the dimensionless quantities~\cite{Feng:2021rst}: 
\begin{eqnarray}
x(r)&\equiv&\epsilon(r)/{k_B T(r)}\\
w(r)&\equiv&{\epsilon_c(r)}/{k_B T(r)}\\ 
\alpha(r)&\equiv&{\mu(r)}/{k_BT(r)}\\
b&\equiv& {k_B T(R)}/{mc^2}
\end{eqnarray}

Then, we use the distribution in Eq.~\ref{eq:distribution} to determine radial profiles for the number density $n(r)$, energy density $\rho(r)c^2$, internal energy density $u(r)$, and pressure $p(r)$ as
\begin{equation}
\label{eq:eos}
\begin{aligned}
n(r)=&4\sqrt{2}\pi gm^3(c^3/h^3)e^{\alpha (R)}\left(\frac{b}{1-bw}\right)^{3/2}\int^{w}_{0}\frac{e^{w-x}-1}{1- e^{\alpha(R)+w-x}}\left(1+\frac{bx/2}{1-bw}\right)^{1/2}\left(1+\frac{bx}{1-bw}\right)x^{1/2}{\rm d} x,\\
\rho(r)=&4\sqrt{2}\pi gm^4(c^3/h^3)e^{\alpha (R)}\left(\frac{b}{1-bw}\right)^{3/2}\int^{w}_{0}\frac{e^{w-x}-1}{1- e^{\alpha(R)+w-x}}\left(1+\frac{bx/2}{1-bw}\right)^{1/2}\left(1+\frac{bx}{1-bw}\right)^2x^{1/2}{\rm d} x,\\
u(r)=&4\sqrt{2}\pi gm^4(c^5/h^3)e^{\alpha (R)}\left(\frac{b}{1-bw}\right)^{5/2}\int^{w}_{0}\frac{e^{w-x}-1}{1- e^{\alpha(R)+w-x}}\left(1+\frac{bx/2}{1-bw}\right)^{1/2}\left(1+\frac{bx}{1-bw}\right)x^{3/2}{\rm d} x,\\
p(r)=&(8/3)\sqrt{2}\pi gm^4(c^5/h^3)e^{\alpha (R)}\left(\frac{b}{1-bw}\right)^{5/2}\int^{w}_{0}\frac{e^{w-x}-1}{1- e^{\alpha(R)+w-x}}\left(1+\frac{bx/2}{1-bw}\right)^{3/2}x^{3/2}{\rm d} x,
\end{aligned}
\end{equation}
respectively, where $g=2s+1$ is the spin multiplicity of the gas particle, $h$ is the Planck constant. They are functions of $b\equiv k_BT(R)/mc^2$, $w(r)\equiv\epsilon_c(r)/k_B T(r)$ and $\alpha(R)\equiv\mu(R)/k_BT(R)$, where $R$ is the  radius of the sphere. All the profiles are determined once the profile of $w(r)$ is solved.
 
In addition, the characteristic size of the system can be determined by the fiducial length in numerical implementation,
\begin{equation}
\label{eq:Length_scale}
\zeta=\lambda_C \left(\frac{m_{\text{Pl}}}{m}\right)\left(\frac{8\pi^3}{ge^{\alpha (R)}}\right)^{1/2}
~{\rm with}\quad
r=\zeta\hat{r},
\end{equation}
where $m_{\text{Pl}}=(\hbar c/G)^{1/2}$ is the Planck mass, $\lambda_C=\hbar/mc$ is the reduced Compton wavelength of the particle ($\hbar=h/2\pi$), and $\hat{r}$ is the dimensionless radius. Furthermore, we can express the dimensional quantities of the system using their corresponding dimensionless counterpart denoted with a ``hat,'' {i.e.}, $n=(c^2/Gm\zeta^2)\hat{n}$, $\rho=(c^2/G\zeta^2)\hat{\rho}$, $u=(c^4/G\zeta^2)\hat{u}$, $p=(c^4/G\zeta^2)\hat{p}$ and $M=(c^2\zeta/G)\hat{M}$.

For a given set of the $\{b, w(0), \alpha(R)\}$ values, we follow the Chandrasekhar criterion~\cite{Chandrasekhar:1964zza} as in~\cite{Feng:2021rst} and find the marginally stable configuration satisfying $\langle\gamma\rangle=\gamma_{\rm cr}$, where $\langle\gamma\rangle$ is the pressure-averaged adiabatic index with $\gamma=1+p/u$ and $\gamma_{\rm cr}$ the corresponding critical value; see Appendix~\ref{sec:index} for their detailed expressions. The instability is triggered when $\langle\gamma\rangle<\gamma_{\rm cr}$. In practice, we vary the degeneracy parameter $\alpha(R)=(-50,-0.5)$ and the associated minimal boundary temperature $b_{\rm min}$ up to $b=5$ that can achieve the instability. To find the corresponding central cutoff $w(0)$ that triggers the instability, we use the fourth-order Runge-Kutta algorithm to solve the TOV equation Eq.~\ref{eq:tov} and obtain the thermodynamical quantities shown in Eq.~\ref{eq:eos}. We then identify marginally stable configurations that satisfy $\langle\gamma\rangle=\gamma_{\rm cr}$. The numerical results are tabulated in Appendix~\ref{sec:solution}. We have also checked that marginally stable configurations are indistinguishable for a Maxwell--Boltzmann distribution and a Bose--Einstein distribution with $\alpha(R)=-50$. 

With our numerical results as tabulated in Appendix~\ref{sec:solution}, we can calculate the critical mass for marginally stable configurations satisfying $\left<\gamma\right>=\gamma_{\rm cr}$. 
From Eq.~\ref{eq:Length_scale} for thermal bosons, the gravitational mass of the bound sphere is given by
\begin{equation}
\label{eq:mass}
M=\frac{m_{\rm Pl}^3}{m^2}\left(\frac{8\pi^3}{ge^{\alpha(R)}}\right)^{1/2}\hat{M}. 
\end{equation}
For given values of degeneracy $\alpha(R)$ and temperature $b=k_BT(R)/mc^2$ at the boundary, there is a corresponding value of $\hat {M}$ for the marginally stable configuration; see Appendix~\ref{sec:solution} for details. Consider the high-temperature regime\,\footnote{For $b\gtrsim0.5$, the effect of pair production/annihilation could make the system gravitationally unbound, which will be detailed in a companion paper.}
$0.1\leq b\leq0.5$, $\hat{M}\approx(1.42\textup{--}5.95)\times10^{-2}$ for both $\alpha(R)=-50$ and $-10$. While $\hat{M}\approx(1.57\textup{--}5.92)\times10^{-2}$ for $\alpha(R)=-5$ exists in $b_{\rm min}=0.11\leq b\leq0.5$, and $\hat{M}\approx(2.84\textup{--}3.90)\times10^{-2}$ for $\alpha(R)=-1$ only in $b_{\rm min}=0.4\leq b\leq0.5$. Therefore, in the high-temperature regime, the critical mass is mainly controlled by $\alpha (R)<0$, up to a unity factor,
\begin{equation}
\label{eq:critical_mass}
M\gtrsim\frac{0.2}{\sqrt{g}} \frac{m^3_{\rm Pl}}{m^2}e^{-\alpha(R)/2}\approx\frac{3.3\times10^5\,{\rm M_\odot}}{\sqrt{g}}\left(\frac{1\,{\rm MeV}}{mc^2}\right)^2e^{-\alpha(R)/2}.
\end{equation}
This is essentially similar to the fermion case~\cite{Feng:2025ybf}, while there is no available phase space for thermal bosons when $\alpha(R)$ approaches zero (Fig.~\ref{fig:regionsBE}), thus no mass to collapse.

\section{The adiabatic index}
\label{sec:index}
For a given configuration solved by the TOV equation, the corresponding critical adiabatic index is calculated by
\begin{align}
\gamma_{\text{cr}}\equiv&\frac{4}{3}+\frac{\int e^{3\Phi+\Lambda}[16p+(e^{2\Lambda}-1)(\rho c^2+p)](e^{2\Lambda}-1)r^2{\rm d}r}{36\int e^{3\Phi+\Lambda}pr^2{\rm d}r}\nonumber\\
&+\frac{4\pi G\int e^{3(\Phi+\Lambda)}[8p+(e^{2\Lambda}+1)(\rho c^2+p)]pr^4{\rm d}r}{9c^4\int e^{3\Phi+\Lambda}pr^2{\rm d}r}+\frac{16\pi^2 G^2\int e^{3\Phi+5\Lambda}(\rho c^2+p)p^2r^6{\rm d}r}{9c^8\int e^{3\Phi+\Lambda}pr^2{\rm d}r}
\end{align}
with $e^{2\Lambda}=\left(1-2GM(r)/rc^2\right)^{-1}$ and $\Phi(R)=-\Lambda(R)$, and the pressure-averaged adiabatic index is 
\begin{equation}
\langle\gamma\rangle\equiv\frac{\int e^{3\Phi+\Lambda}\gamma(r) pr^2{\rm d}r}{\int e^{3\Phi+\Lambda}pr^2{\rm d}r}.
\end{equation}
The system is marginally stable when $\langle\gamma\rangle=\gamma_{\rm cr}$.

\section{Numerical results of the truncated Bose--Einstein model}
\label{sec:solution}
In this section, we present the numerical results for marginally stable configurations obtained from solutions of the TOV equation. The effects of pair production and annihilation of dark matter particles within the sphere are not included here. These processes may become relevant for $b > 0.1$, and we will address them in a forthcoming companion paper.

In Tables~\ref{table:MB}\textup{--}\ref{table:BEm0pt5}, we show marginally stable configurations for $\alpha(R)$ ranging from $-50$ to $-0.5$. These configurations satisfy the adiabatic index criterion $\langle\gamma\rangle=\gamma_{{\rm cr}}$. From the 1st to 12th columns, we show their boundary temperature $b=k_B T(R)/mc^2$, central cutoff function $w(0)=\epsilon_c(0)/k_BT(0)$, gravitational mass $\hat M$, system radius $\hat R$, compactness $C = GM(R)/c^2R=\hat{M}/\hat{R}$, central interior redshift $Z(0)=e^{-\Phi(0)}-1$, central energy cutoff $\epsilon_c(0)$, central energy density $\hat \rho(0)$, central pressure $\hat p(0)$, central velocity dispersion $v(0)$, boundary velocity dispersion $v(R)$, and $\langle\gamma\rangle=\gamma_{\text{cr}}$. 

In Table~\ref{table:BEC}, we show a sequence of configurations of a pure gravitating BEC for $\hat{\rho}(0)$ ranging from $10^{-3}$ to $10^3$. From the 1st to 12th columns, we show their gravitational mass $\hat M$, rest mass $\hat M_{\rm rest}$, fractional binding energy $\varepsilon=(\hat{M}_{\rm rest}-\hat{M})/\hat{M}_{\rm rest}$, system radius $\hat R$, compactness $C = GM(R)/c^2R=\hat{M}/\hat{R}$, central interior redshift $Z(0)=e^{-\Phi(0)}-1$, central energy density $\hat \rho(0)$, central pressure $\hat p(0)$, central velocity dispersion $v(0)$, boundary velocity dispersion $v(R)$, $\langle\gamma\rangle$, and $\gamma_{\text{cr}}$. All quantities with a ``hat'' are made dimensionless using $\zeta_\lambda=\sqrt{c^2/G\rho_\lambda}$ with $\rho_\lambda=m/3\lambda\lambda_{C}^3$ and $\lambda_C=\hbar/mc$, i.e., $\rho=(c^2/G\zeta_\lambda^2)\hat{\rho}$, $p=(c^4/G\zeta_\lambda^2)\hat{p}$, $M=(c^2\zeta_\lambda/G)\hat{M}$, and $R=\zeta_\lambda\hat{R}$.

\begin{table}
  \caption{Marginally stable configurations at different boundary temperature $b=k_BT(R)/mc^2$ for a Bose–Einstein distribution with $\alpha(R)=-50$, corresponding to a non-degenerate core. In this case, dynamical instability cannot be achieved for $b<0.09$. Marginally stable configurations are indistinguishable for a Bose--Einstein distribution with $\alpha(R)=-50$ and a Maxwell--Boltzmann distribution for $b\geq0.09$.}
 \centering
 \resizebox{\columnwidth}{!}{
 \begin{tabular}{l l l l l l l l l l l l}
  \hline\hline
  $b$  &  $w(0)$  & $\hat{M}$ & $\hat{R}$ & $C=\hat{M}/\hat{R}$ & $Z(0)$ & $\epsilon_c(0)/mc^2$ & $\hat{\rho}(0)$ & $\hat{p}(0)$ & $v(0)/c$ & $v(R)/c$ & $\langle\gamma\rangle=\gamma_{\text{cr}}$ \\ [0.5ex] 
  \hline\hline
$5.0$ & $6.48150\times10^{-2}$  & $2.06015\times10^{-1}$ & $2.59700\times10^{0}$ & $7.93280\times10^{-2}$ & $6.12906\times10^{-1}$ & $4.79448\times10^{-1}$ & $1.60344\times10^{-1}$ & $1.71013\times10^{-2}$ & $5.65650\times10^{-1}$ & $3.36500\times10^{-3}$ & 1.62358 \\
$3.0$ & $1.08185\times10^{-1}$  & $1.58573\times10^{-1}$ & $2.00600\times10^{0}$ & $7.90492\times10^{-2}$ & $6.13491\times10^{-1}$ & $4.80491\times10^{-1}$ & $2.71859\times10^{-1}$ & $2.89847\times10^{-2}$ & $5.65552\times10^{-1}$ & $5.01669\times10^{-3}$ & 1.62356 \\
$2.0$ & $1.62585\times10^{-1}$  & $1.28444\times10^{-1}$ & $1.63300\times10^{0}$ & $7.86552\times10^{-2}$ & $6.14252\times10^{-1}$ & $4.81854\times10^{-1}$ & $4.16754\times10^{-1}$ & $4.44142\times10^{-2}$ & $5.65434\times10^{-1}$ & $8.39347\times10^{-4}$ & 1.62354 \\
$1.0$ & $3.27070\times10^{-1}$  & $8.86277\times10^{-2}$ & $1.14300\times10^{0}$ & $7.75395\times10^{-2}$ & $6.16612\times10^{-1}$ & $4.86021\times10^{-1}$ & $8.91191\times10^{-1}$ & $9.48500\times10^{-2}$ & $5.65059\times10^{-1}$ & $5.65015\times10^{-3}$ & 1.62347 \\
\hline
$0.5$ & $6.62445\times10^{-1}$  & $5.95204\times10^{-2}$ & $7.93001\times10^{-1}$ & $7.50572\times10^{-2}$ & $6.21927\times10^{-1}$ & $4.95258\times10^{-1}$ & $2.05635\times10^{0}$ & $2.18273\times10^{-1}$ & $5.64303\times10^{-1}$ & $3.66372\times10^{-3}$ & 1.62333 \\
$0.3$ & $1.12526\times10^{0}$  & $4.27849\times10^{-2}$ & $5.99001\times10^{-1}$ & $7.14271\times10^{-2}$ & $6.30406\times10^{-1}$ & $5.09562\times10^{-1}$ & $4.23693\times10^{0}$ & $4.48081\times10^{-1}$ & $5.63266\times10^{-1}$ &  $9.11920\times10^{-3}$ & 1.62311 \\
$0.2$ & $1.73635\times10^{0}$  & $3.14517\times10^{-2}$ & $4.77001\times10^{-1}$ & $6.59364\times10^{-2}$ & $6.44181\times10^{-1}$ & $5.31996\times10^{-1}$ & $8.65548\times10^{0}$ & $9.11403\times10^{-1}$ & $5.62044\times10^{-1}$ &  $7.05363\times10^{-3}$ & 1.62278 \\
\hline
$0.15$ & $2.39865\times10^{0}$  & $2.41230\times10^{-2}$ & $4.07001\times10^{-1}$ & $5.92702\times10^{-2}$ & $6.63548\times10^{-1}$ & $5.61946\times10^{-1}$ &  $1.68117\times10^{1}$ & $1.76500\times10^{0}$ & $5.61211\times10^{-1}$  &  $9.52828\times10^{-3}$ & 1.62239 \\
$0.14$ & $2.60081\times10^{0}$  & $2.24259\times10^{-2}$ & $3.93001\times10^{-1}$ & $5.70632\times10^{-2}$ & $6.70637\times10^{-1}$ & $5.72538\times10^{-1}$ & $2.03949\times10^{1}$ & $2.14055\times10^{0}$ & $5.61128\times10^{-1}$  &  $1.01614\times10^{-2}$ & 1.62225 \\
$0.13$ & $2.84350\times10^{0}$  & $2.06203\times10^{-2}$ & $3.80001\times10^{-1}$ & $5.42638\times10^{-2}$ & $6.80073\times10^{-1}$ & $5.86379\times10^{-1}$ & $2.56589\times10^{1}$ & $2.69362\times10^{0}$ & $5.61190\times10^{-1}$  &  $8.83738\times10^{-3}$ & 1.62209 \\
$0.12$ & $3.14240\times10^{0}$  & $1.86835\times10^{-2}$ & $3.69001\times10^{-1}$ & $5.06326\times10^{-2}$ & $6.93337\times10^{-1}$ & $6.05343\times10^{-1}$ & $3.40099\times10^{1}$ & $3.57521\times10^{0}$ & $5.61577\times10^{-1}$  &  $5.28167\times10^{-3}$ & 1.62188 \\
$0.11$ & $3.52490\times10^{0}$  & $1.65825\times10^{-2}$ & $3.62001\times10^{-1}$ & $4.58080\times10^{-2}$ & $7.13594\times10^{-1}$ & $6.33260\times10^{-1}$ & $4.88977\times10^{1}$ & $5.16148\times10^{0}$ & $5.62734\times10^{-1}$  &  $6.38807\times10^{-3}$ & 1.62159 \\
\hline
$0.1$ & $4.05150\times10^{0}$  & $1.42556\times10^{-2}$ & $3.68001\times10^{-1}$ & $3.87378\times10^{-2}$ & $7.50107\times10^{-1}$ & $6.81035\times10^{-1}$ & $8.17923\times10^{1}$ & $8.74006\times10^{0}$ & $5.66189\times10^{-1}$  &  $8.76561\times10^{-3}$ & 1.62117 \\
\hline
$0.09$ & $5.08620\times10^{0}$  & $1.13990\times10^{-2}$ & $4.83001\times10^{-1}$ & $2.36004\times10^{-2}$ & $8.89250\times10^{-1}$ & $8.44163\times10^{-1}$ & $2.57654\times10^{2}$ & $2.96813\times10^{1}$ & $5.87872\times10^{-1}$  &  $5.72277\times10^{-3}$ & 1.62023 \\
[0.5ex]
  \hline\hline
 \end{tabular}
 }

 \label{table:MB}
\end{table}

\begin{table}
  \caption{Marginally stable configurations at different boundary temperature $b=k_BT(R)/mc^2$ for a Bose–Einstein distribution with $\alpha(R)=-10$, corresponding to a non-degenerate core. In this case, dynamical instability cannot be achieved for $b<0.09$. BEC must happen for $w(0\leq r\leq r_c)=10$ at $b<0.09$ in order to have marginally stable points.}
 \centering
 \resizebox{\columnwidth}{!}{
 \begin{tabular}{l l l l l l l l l l l l}
  \hline\hline
  $b$  &  $w(0)$  & $\hat{M}$ & $\hat{R}$ & $C=\hat{M}/\hat{R}$ & $Z(0)$ & $\epsilon_c(0)/mc^2$ & $\hat{\rho}(0)$ & $\hat{p}(0)$ & $v(0)/c$ & $v(R)/c$ & $\langle\gamma\rangle=\gamma_{\text{cr}}$ \\ [0.5ex] 
  \hline\hline
$5.0$ & $6.48150\times10^{-2}$  & $2.06010\times10^{-1}$ & $2.59700\times10^{0}$ & $7.93261\times10^{-2}$ & $6.12905\times10^{-1}$ & $4.79449\times10^{-1}$ & $1.60352\times10^{-1}$ & $1.71021\times10^{-2}$ & $5.65650\times10^{-1}$ & $3.07825\times10^{-3}$ & 1.62358 \\
$3.0$ & $1.08185\times10^{-1}$  & $1.58569\times10^{-1}$ & $2.00600\times10^{0}$ & $7.90474\times10^{-2}$ & $6.13491\times10^{-1}$ & $4.80492\times10^{-1}$ & $2.71872\times10^{-1}$ & $2.89860\times10^{-2}$ & $5.65552\times10^{-1}$ & $4.82900\times10^{-3}$ & 1.62356 \\
$2.0$ & $1.62585\times10^{-1}$  & $1.28441\times10^{-1}$ & $1.63200\times10^{0}$ & $7.87014\times10^{-2}$ & $6.14252\times10^{-1}$ & $4.81828\times10^{-1}$ & $4.16774\times10^{-1}$ & $4.44163\times10^{-2}$ & $5.65433\times10^{-1}$ & $6.91964\times10^{-3}$ & 1.62354 \\
$1.0$ & $3.27070\times10^{-1}$  & $8.86253\times10^{-2}$ & $1.14300\times10^{0}$ & $7.75374\times10^{-2}$ & $6.16612\times10^{-1}$ & $4.86022\times10^{-1}$ & $8.91240\times10^{-1}$ & $9.48549\times10^{-2}$ & $5.65058\times10^{-1}$ & $5.48513\times10^{-3}$ & 1.62347 \\
\hline
$0.5$ & $6.62445\times10^{-1}$  & $5.95185\times10^{-2}$ & $7.93001\times10^{-1}$ & $7.50548\times10^{-2}$ & $6.21926\times10^{-1}$ & $4.95259\times10^{-1}$ & $2.05649\times10^{0}$ & $2.18287\times10^{-1}$ & $5.64302\times10^{-1}$ & $3.41271\times10^{-3}$ & 1.62333 \\
$0.3$ & $1.12528\times10^{0}$  & $4.27826\times10^{-2}$ & $5.99001\times10^{-1}$ & $7.14233\times10^{-2}$ & $6.30419\times10^{-1}$ & $5.09578\times10^{-1}$ & $4.23762\times10^{0}$ & $4.48158\times10^{-1}$ & $5.63269\times10^{-1}$ & $8.96816\times10^{-3}$ & 1.62311 \\
$0.2$ & $1.73638\times10^{0}$  & $3.14495\times10^{-2}$ & $4.77001\times10^{-1}$ & $6.59317\times10^{-2}$ & $6.44190\times10^{-1}$ & $5.32011\times10^{-1}$ & $8.65730\times10^{0}$ & $9.11592\times10^{-1}$ & $5.62043\times10^{-1}$ & $6.92353\times10^{-3}$ & 1.62278 \\
\hline
$0.15$ & $2.39870\times10^{0}$  & $2.41206\times10^{-2}$ & $4.07001\times10^{-1}$ & $5.92642\times10^{-2}$ & $6.63557\times10^{-1}$ & $5.61965\times10^{-1}$ & $1.68171\times10^{1}$ & $1.76551\times10^{0}$ & $5.61204\times10^{-1}$ & $9.52818\times10^{-3}$ & 1.62239 \\
$0.14$ & $2.60090\times10^{0}$  & $2.24231\times10^{-2}$ & $3.93001\times10^{-1}$ & $5.70561\times10^{-2}$ & $6.70656\times10^{-1}$ & $5.72569\times10^{-1}$ & $2.04037\times10^{1}$ & $2.14141\times10^{0}$ & $5.61121\times10^{-1}$ & $1.01851\times10^{-2}$ & 1.62225 \\
$0.13$ & $2.84370\times10^{0}$  & $2.06167\times10^{-2}$ & $3.80001\times10^{-1}$ & $5.42544\times10^{-2}$ & $6.80122\times10^{-1}$ & $5.86444\times10^{-1}$ & $2.56761\times10^{1}$ & $2.69541\times10^{0}$ & $5.61187\times10^{-1}$ & $8.89810\times10^{-3}$ & 1.62209 \\
$0.12$ & $3.14270\times10^{0}$  & $1.86794\times10^{-2}$ & $3.69001\times10^{-1}$ & $5.06216\times10^{-2}$ & $6.93407\times10^{-1}$ & $6.05434\times10^{-1}$ & $3.40408\times10^{1}$ & $3.57841\times10^{0}$ & $5.61572\times10^{-1}$ & $5.59585\times10^{-3}$ & 1.62188 \\
$0.11$ & $3.52555\times10^{0}$  & $1.65770\times10^{-2}$ & $3.62001\times10^{-1}$ & $4.57926\times10^{-2}$ & $7.13749\times10^{-1}$ & $6.33445\times10^{-1}$ & $4.89757\times10^{1}$ & $5.16977\times10^{0}$ & $5.62738\times10^{-1}$ & $6.99840\times10^{-3}$ & 1.62159 \\
\hline
$0.1$ & $4.05285\times10^{0}$  & $1.42484\times10^{-2}$ & $3.69001\times10^{-1}$ & $3.86133\times10^{-2}$ & $7.50422\times10^{-1}$ & $6.81476\times10^{-1}$ & $8.20304\times10^{1}$ & $8.76572\times10^{0}$ & $5.66196\times10^{-1}$ & $1.22065\times10^{-3}$ & 1.62117 \\
\hline
$0.09$ & $5.12000\times10^{0}$  & $1.13595\times10^{-2}$ & $4.93001\times10^{-1}$ & $2.30416\times10^{-2}$ & $8.98789\times10^{-1}$ & $8.54564\times10^{-1}$ & $2.70931\times10^{2}$ & $3.13829\times10^{1}$ & $5.89492\times10^{-1}$ & $5.95293\times10^{-3}$ & 1.62019 \\
[0.5ex]
  \hline\hline
 \end{tabular}
 }
 \label{table:BEm10}
\end{table}

\begin{table}
  \caption{Marginally stable configurations at different boundary temperature $b=k_BT(R)/mc^2$ for a Bose–Einstein distribution with $\alpha(R)=-5$, corresponding to a non-degenerate core. In this case, dynamical instability cannot be achieved for $b<0.11$. BEC must happen for $w(0\leq r\leq r_c)=5$ at $b<0.11$ in order to have marginally stable points.}
 \centering
 \resizebox{\columnwidth}{!}{
 \begin{tabular}{l l l l l l l l l l l l}
  \hline\hline
  $b$  &  $w(0)$  & $\hat{M}$ & $\hat{R}$ & $C=\hat{M}/\hat{R}$ & $Z(0)$ & $\epsilon_c(0)/mc^2$ & $\hat{\rho}(0)$ & $\hat{p}(0)$ & $v(0)/c$ & $v(R)/c$ & $\langle\gamma\rangle=\gamma_{\text{cr}}$ \\ [0.5ex] 
  \hline\hline
$5.0$ & $6.48170\times10^{-2}$  & $2.05293\times10^{-1}$ & $2.58800\times10^{0}$ & $7.93249\times10^{-2}$ & $6.12918\times10^{-1}$ & $4.79468\times10^{-1}$ & $1.61489\times10^{-1}$ & $1.72233\times10^{-2}$ & $5.65648\times10^{-1}$ & $3.78285\times10^{-3}$ & 1.62358 \\
$3.0$ & $1.08190\times10^{-1}$  & $1.58004\times10^{-1}$ & $1.99900\times10^{0}$ & $7.90413\times10^{-2}$ & $6.13507\times10^{-1}$ & $4.80523\times10^{-1}$ & $2.73861\times10^{-1}$ & $2.91975\times10^{-2}$ & $5.65547\times10^{-1}$ & $5.25971\times10^{-3}$ & 1.62356 \\
$2.0$ & $1.62600\times10^{-1}$  & $1.27966\times10^{-1}$ & $1.62700\times10^{0}$ & $7.86517\times10^{-2}$ & $6.14294\times10^{-1}$ & $4.81913\times10^{-1}$ & $4.19988\times10^{-1}$ & $4.47585\times10^{-2}$ & $5.65432\times10^{-1}$ & $3.61058\times10^{-3}$ & 1.62354 \\
$1.0$ & $3.27130\times10^{-1}$  & $8.82646\times10^{-2}$ & $1.13900\times10^{0}$ & $7.74930\times10^{-2}$ & $6.16690\times10^{-1}$ & $4.86160\times10^{-1}$ & $8.99061\times10^{-1}$ & $9.56836\times10^{-2}$ & $5.65047\times10^{-1}$ & $4.47708\times10^{-3}$ & 1.62347 \\
\hline
$0.5$ & $6.62740\times10^{-1}$  & $5.92204\times10^{-2}$ & $7.90001\times10^{-1}$ & $7.49625\times10^{-2}$ & $6.22122\times10^{-1}$ & $4.95593\times10^{-1}$ & $2.08035\times10^{0}$ & $2.20794\times10^{-1}$ & $5.64269\times10^{-1}$ & $1.93680\times10^{-3}$ & 1.62332 \\
$0.3$ & $1.12642\times10^{0}$  & $4.24925\times10^{-2}$ & $5.97001\times10^{-1}$ & $7.11766\times10^{-2}$ & $6.30902\times10^{-1}$ & $5.10392\times10^{-1}$ & $4.31154\times10^{0}$ & $4.55841\times10^{-1}$ & $5.63185\times10^{-1}$ & $4.75599\times10^{-3}$ & 1.62309 \\
$0.2$ & $1.74070\times10^{0}$  & $3.11191\times10^{-2}$ & $4.75001\times10^{-1}$ & $6.55138\times10^{-2}$ & $6.45551\times10^{-1}$ & $5.34033\times10^{-1}$ & $8.93060\times10^{0}$ & $9.39739\times10^{-1}$ & $5.61854\times10^{-1}$ & $7.86951\times10^{-3}$ & 1.62275 \\
\hline
$0.15$ & $2.41305\times10^{0}$  & $2.36937\times10^{-2}$ & $4.07001\times10^{-1}$ & $5.82154\times10^{-2}$ & $6.67340\times10^{-1}$ & $5.67286\times10^{-1}$ & $1.78990\times10^{1}$ & $1.87641\times10^{0}$ & $5.60802\times10^{-1}$ & $3.41279\times10^{-3}$ & 1.62231 \\
$0.14$ & $2.62130\times10^{0}$  & $2.19518\times10^{-2}$ & $3.94001\times10^{-1}$ & $5.57150\times10^{-2}$ & $6.75861\times10^{-1}$ & $5.79734\times10^{-1}$ & $2.20708\times10^{1}$ & $2.31239\times10^{0}$ & $5.60637\times10^{-1}$ & $4.67995\times10^{-4}$ & 1.62216 \\
$0.13$ & $2.87470\times10^{0}$  & $2.00797\times10^{-2}$ & $3.82001\times10^{-1}$ & $5.25646\times10^{-2}$ & $6.87796\times10^{-1}$ & $5.96673\times10^{-1}$ & $2.85165\times10^{1}$ & $2.98724\times10^{0}$ & $5.60594\times10^{-1}$ & $7.02863\times10^{-3}$ & 1.62196 \\
$0.12$ & $3.19540\times10^{0}$  & $1.80339\times10^{-2}$ & $3.74001\times10^{-1}$ & $4.82189\times10^{-2}$ & $7.06181\times10^{-1}$ & $6.21886\times10^{-1}$ & $3.97295\times10^{1}$ & $4.16615\times10^{0}$ & $5.60882\times10^{-1}$ & $7.19578\times10^{-3}$ & 1.62169 \\
$0.11$ & $3.63692\times10^{0}$  & $1.57129\times10^{-2}$ & $3.77001\times10^{-1}$ & $4.16787\times10^{-2}$ & $7.40772\times10^{-1}$ & $6.66758\times10^{-1}$ & $6.45488\times10^{1}$ & $6.80229\times10^{0}$ & $5.62269\times10^{-1}$ & $1.00370\times10^{-2}$ & 1.62125 \\
[0.5ex]
  \hline\hline
 \end{tabular}
 }
 \label{table:BEm5}
\end{table}

\begin{table}
  \caption{Marginally stable configurations at different boundary temperature $b=k_BT(R)/mc^2$ for a Bose–Einstein distribution with $\alpha(R)=-1$, corresponding to a non-degenerate core. In this case, dynamical instability cannot be achieved for $b<0.4$. BEC must happen for $w(0\leq r\leq r_c)=1$ at $b<0.4$ in order to have marginally stable points.}
 \centering
 \resizebox{\columnwidth}{!}{
 \begin{tabular}{l l l l l l l l l l l l}
  \hline\hline
  $b$  &  $w(0)$  & $\hat{M}$ & $\hat{R}$ & $C=\hat{M}/\hat{R}$ & $Z(0)$ & $\epsilon_c(0)/mc^2$ & $\hat{\rho}(0)$ & $\hat{p}(0)$ & $v(0)/c$ & $v(R)/c$ & $\langle\gamma\rangle=\gamma_{\text{cr}}$ \\ [0.5ex] 
  \hline\hline
$5.0$ & $6.49895\times10^{-2}$  & $1.61952\times10^{-1}$ & $2.05500\times10^{0}$ & $7.88089\times10^{-2}$ & $6.13979\times10^{-1}$ & $4.81355\times10^{-1}$ & $2.61607\times10^{-1}$ & $2.78834\times10^{-2}$ & $5.65469\times10^{-1}$ & $4.41211\times10^{-3}$ & 1.62355 \\
$3.0$ & $1.08694\times10^{-1}$  & $1.23652\times10^{-1}$ & $1.58300\times10^{0}$ & $7.81126\times10^{-2}$ & $6.15396\times10^{-1}$ & $4.83859\times10^{-1}$ & $4.53639\times10^{-1}$ & $4.83113\times10^{-2}$ & $5.65236\times10^{-1}$ & $1.24702\times10^{-3}$ & 1.62350 \\
$2.0$ & $1.63800\times10^{-1}$  & $9.90824\times10^{-2}$ & $1.28300\times10^{0}$ & $7.72271\times10^{-2}$ & $6.17320\times10^{-1}$ & $4.87201\times10^{-1}$ & $7.16945\times10^{-1}$ & $7.62675\times10^{-2}$ & $5.64921\times10^{-1}$ & $3.89377\times10^{-3}$ & 1.62345 \\
$1.0$ & $3.33030\times10^{-1}$  & $6.58069\times10^{-2}$ & $8.88001\times10^{-1}$ & $7.41068\times10^{-2}$ & $6.24505\times10^{-1}$ & $4.99309\times10^{-1}$ & $1.71610\times10^{0}$ & $1.81808\times10^{-1}$ & $5.63762\times10^{-1}$ & $3.79838\times10^{-3}$ & 1.62326 \\
\hline
$0.5$ & $7.05170\times10^{-1}$  & $3.90184\times10^{-2}$ & $6.08001\times10^{-1}$ & $6.41748\times10^{-2}$ & $6.54289\times10^{-1}$ & $5.44561\times10^{-1}$ & $6.09851\times10^{0}$ & $6.34601\times10^{-1}$ & $5.58726\times10^{-1}$ & $8.27840\times10^{-3}$ & 1.62257 \\
\hline
$0.40208$ & $1.00000\times10^{0}$  & $2.84108\times10^{-2}$ & $5.89001\times10^{-1}$ & $4.82357\times10^{-2}$ & $7.59446\times10^{-1}$ & $6.72449\times10^{-1}$ & $2.99265\times10^{1}$ & $2.37776\times10^{0}$ & $4.88222\times10^{-1}$ & $4.44351\times10^{-3}$ & 1.62105 \\
[0.5ex]
  \hline\hline
 \end{tabular}
 }
 \label{table:BEm1}
\end{table}

\begin{table}
  \caption{Marginally stable configurations at different boundary temperature $b=k_BT(R)/mc^2$ for a Bose–Einstein distribution with $\alpha(R)=-0.5$, corresponding to a non-degenerate core. In this case, dynamical instability cannot be achieved for $b<0.8$. BEC must happen for $w(0\leq r\leq r_c)=0.5$ at $b<0.8$ in order to have marginally stable points.}
 \centering
 \resizebox{\columnwidth}{!}{
 \begin{tabular}{l l l l l l l l l l l l}
  \hline\hline
  $b$  &  $w(0)$  & $\hat{M}$ & $\hat{R}$ & $C=\hat{M}/\hat{R}$ & $Z(0)$ & $\epsilon_c(0)/mc^2$ & $\hat{\rho}(0)$ & $\hat{p}(0)$ & $v(0)/c$ & $v(R)/c$ & $\langle\gamma\rangle=\gamma_{\text{cr}}$ \\ [0.5ex] 
  \hline\hline
$5.0$ & $6.52990\times10^{-2}$  & $1.25310\times10^{-1}$ & $1.60900\times10^{0}$ & $7.78809\times10^{-2}$ & $6.15922\times10^{-1}$ & $4.84763\times10^{-1}$ & $4.43484\times10^{-1}$ & $4.72153\times10^{-2}$ & $5.65149\times10^{-1}$ & $3.53529\times10^{-3}$ & 1.62349 \\
$3.0$ & $1.09642\times10^{-1}$  & $9.42484\times10^{-2}$ & $1.23200\times10^{0}$ & $7.65003\times10^{-2}$ & $6.19037\times10^{-1}$ & $4.90113\times10^{-1}$ & $8.02845\times10^{-1}$ & $8.53158\times10^{-2}$ & $5.64624\times10^{-1}$ & $7.86822\times10^{-3}$ & 1.62340 \\
$2.0$ & $1.66259\times10^{-1}$  & $7.38859\times10^{-2}$ & $9.93001\times10^{-1}$ & $7.44066\times10^{-2}$ & $6.23831\times10^{-1}$ & $4.98159\times10^{-1}$ & $1.35464\times10^{0}$ & $1.43552\times10^{-1}$ & $5.63836\times10^{-1}$ & $3.77504\times10^{-3}$ & 1.62327 \\
$1.0$ & $3.51100\times10^{-1}$  & $4.41888\times10^{-2}$ & $6.80001\times10^{-1}$ & $6.49834\times10^{-2}$ & $6.52009\times10^{-1}$ & $5.41017\times10^{-1}$ & $4.67989\times10^{0}$ & $4.87236\times10^{-1}$ & $5.58872\times10^{-1}$ & $9.09096\times10^{-3}$ & 1.62262 \\
\hline
$0.79835$ & $5.00000\times10^{-1}$  & $3.21537\times10^{-2}$ & $6.51001\times10^{-1}$ & $4.93912\times10^{-2}$ & $7.53085\times10^{-1}$ & $6.64326\times10^{-1}$ & $2.24706\times10^{1}$ & $1.78692\times10^{0}$ & $4.88434\times10^{-1}$ & $8.22334\times10^{-3}$ & 1.62112 \\
[0.5ex]
  \hline\hline
 \end{tabular}
 }
 \label{table:BEm0pt5}
\end{table}

\begin{table}
  \caption{A sequence of solutions of a pure self-gravitating BEC. The marginally stable point, $\langle\gamma\rangle=\gamma_{\rm cr}$, happens at $\hat{\rho}(0)\approx5.64$ according to Chandrasekhar's criterion. While the fractional binding energy reaches the maxima of $\varepsilon\approx0.065$ at around $\hat{\rho}(0)\approx4.8$, and becomes nearly zero at $\hat{\rho}(0)\approx58.2$, after which the fractional binding energy $\varepsilon\lesssim0$. Thus the BEC system cannot be gravitationally bound for $\hat{\rho}(0)\gtrsim58.2$.}
 \centering
 \resizebox{\columnwidth}{!}{
 \begin{tabular}{l l c l l l l l l l l l}
  \hline\hline
  $\hat{M}$ & $\hat{M}_{\rm rest}$ & $\varepsilon$ & $\hat{R}$ & $C=\hat{M}/\hat{R}$ & $Z(0)$ & $\hat{\rho}(0)$ & $\hat{p}(0)$ & $v(0)/c$ & $v(R)/c$ & $\langle\gamma\rangle$ & $\gamma_{\text{cr}}$ \\ [0.5ex] 
  \hline\hline
$6.02276\times10^{-5}$ & $6.02326\times10^{-5}$  & $8.32572\times10^{-5}$ & $3.61001\times10^{-1}$ & $1.66835\times10^{-4}$ & $3.33198\times10^{-4}$ & $1.00000\times10^{-3}$ & $8.32917\times10^{-8}$ & $1.58074\times10^{-2}$ & $6.90049\times10^{-4}$ & $1.99979$ & 1.33352 \\
$3.54289\times10^{-2}$ & $3.78936\times10^{-2}$  & $6.50421\times10^{-2}$ & $2.21001\times10^{-1}$ & $1.60311\times10^{-1}$ & $6.88937\times10^{-1}$ & $4.80000\times10^0$ & $6.61121\times10^{-1}$ & $6.42807\times10^{-1}$ & $1.91589\times10^{-2}$ & $1.73884$ & 1.69743 \\
$3.53415\times10^{-2}$ & $3.77871\times10^{-2}$  & $6.47192\times10^{-2}$ & $2.14001\times10^{-1}$ & $1.65147\times10^{-1}$ & $7.50118\times10^{-1}$ & $5.64165\times10^0$ & $8.29123\times10^{-1}$ & $6.63999\times10^{-1}$ & $7.94230\times10^{-3}$ & $1.72569$ & 1.72569 \\
$2.55753\times10^{-2}$ & $2.55753\times10^{-2}$  & $3.53547\times10^{-9}$ & $1.45001\times10^{-1}$ & $1.76380\times10^{-1}$ & $1.89980\times10^{0}$ & $5.82010\times10^1$ & $1.49375\times10^1$ & $8.77475\times10^{-1}$ & $5.28003\times10^{-2}$ & $1.60689$ & 2.05735 \\
$2.06819\times10^{-2}$ & $1.96078\times10^{-2}$  & $-5.47774\times10^{-2}$ & $1.60001\times10^{-1}$ & $1.29261\times10^{-1}$ & $4.37442\times10^{0}$ & $1.00000\times10^{3}$ & $3.12908\times10^{2}$ & $9.68877\times10^{-1}$ & $1.87439\times10^{-2}$ & $1.63772$ & 1.92777 \\
[0.5ex]
  \hline\hline
 \end{tabular}
 }
 \label{table:BEC}
\end{table}

\end{document}